\documentclass[aps,prab,reprint,amsmath,amssymb]{revtex4-2}
\usepackage{graphicx,multirow,bm,microtype}
\usepackage{xcolor}
\definecolor{linkblue}{RGB}{19,64,131}
\usepackage[colorlinks=true,allcolors=linkblue]{hyperref}
\newcommand{\Bsh}{B_{\rm sh}}
\newcommand{\av}[1]{\langle #1\rangle}
\begin{document}

\title{Effect of impurities on the superheating field of superconductors near the type-I--type-II boundary: Implications for impurity-diffused niobium}

\author{Takayuki Kubo}
\email{kubotaka@post.kek.jp}
\affiliation{High Energy Accelerator Research Organization (KEK), Tsukuba, Ibaraki 305-0801, Japan}
\affiliation{The Graduate University for Advanced Studies (Sokendai), Hayama, Kanagawa 240-0193, Japan}

\begin{abstract}
The effect of nonmagnetic impurities on the superheating field $\Bsh$ of superconductors near the type-I--type-II boundary is investigated using nonlinear nonlocal Eilenberger theory.
The superconducting material is characterized by the intrinsic parameter $\kappa_0=\lambda_0/\xi_0$ and the electronic mean free path $\ell$, where $\lambda_0$ and $\xi_0$ are the clean-limit London penetration depth and the BCS coherence length, respectively.
The stability of the Meissner state is examined against both one- and two-dimensional perturbations.
For a Nb-like material with $\kappa_0\simeq0.7$, $\Bsh$ decreases monotonically as $\ell$ is reduced
from $15\xi_0$ to $\xi_0$ at $T/T_c=0.2$, in contrast to the nonmonotonic behavior found previously for
large-$\kappa_0$ superconductors.
For $\ell=\xi_0$, a mean free path close to the optimal range for high-$Q_0$ Nb cavities, $\Bsh$ is approximately $1.26B_c(T)$, about $12\%$ below the clean-limit value $1.44B_c(T)$, where $B_c(T)$ is the thermodynamic critical field.
This corresponds to an intrinsic accelerating-gradient limit of about $59\,\mathrm{MV/m}$ for a uniformly
impurity-doped TESLA-shaped Nb cavity.
\end{abstract}

\maketitle

The superheating field $\Bsh$ marks the loss of metastability of the Meissner state at an ideal surface~\cite{Fink}.
It sets an intrinsic limit on the accelerating gradient of superconducting radio-frequency (SRF) cavities for particle accelerators~\cite{Padamsee,GurevichRF,KuboRRR}.
Determining $\Bsh$ is particularly challenging for SRF applications because the operating temperatures are well below $T_c$, where Ginzburg--Landau (GL) theory is not applicable and a microscopic treatment is required.
For niobium (Nb), with an intrinsic $\kappa_0\sim1$, spatially nonlocal electrodynamics must also be taken into account.
Here, $\kappa_0:=\lambda_0/\xi_0$, where $\lambda_0$ is the zero-temperature London penetration depth in the clean limit and $\xi_0=\hbar v_F/(\pi\Delta_0)$ is the BCS coherence length, with $v_F$ the Fermi velocity and $\Delta_0$ the zero-temperature bulk pair potential.
The determination of $\Bsh$ in this regime had long remained an open problem even in the clean limit.
The preceding Letter~\cite{clean} solved the nonlinear, nonlocal Eilenberger stability problem for clean superconductors near the type-I--type-II boundary.
For the Nb-like parameter $\kappa_0=0.732$, corresponding to $\kappa_{\rm GL}\simeq0.7$ in the clean limit, the calculation yielded $\Bsh\simeq290\,\mathrm{mT}$ at $T/T_c=0.2$, corresponding to approximately $67\,\mathrm{MV/m}$ for a TESLA-shaped cavity.

Table~I summarizes the current status of microscopic calculations of $\Bsh$~\cite{clean, Galaiko, Cat, Lin, Usadel, Dynes}.
One important problem has remained unresolved: the microscopic determination of $\Bsh$ in the intermediate-scattering regime for superconductors with an intrinsic $\kappa_0$ near the type-I--type-II boundary.
This problem is of particular practical interest to the SRF community because several surface treatments developed to achieve high quality factors $Q_0$ in Nb cavities rely on the controlled incorporation of nitrogen, titanium, or oxygen into the RF surface layer~\cite{N, Konomi, Chen2018,Dhakal_review, Ti,Lechner2021,O,Posen2020,Ito2021,Pan2024,Bate2025,Yu2025}.
How does the accompanying reduction in the mean free path affect the intrinsic field limit?

\begin{figure}[t]
\centering
\includegraphics[width=0.75\linewidth]{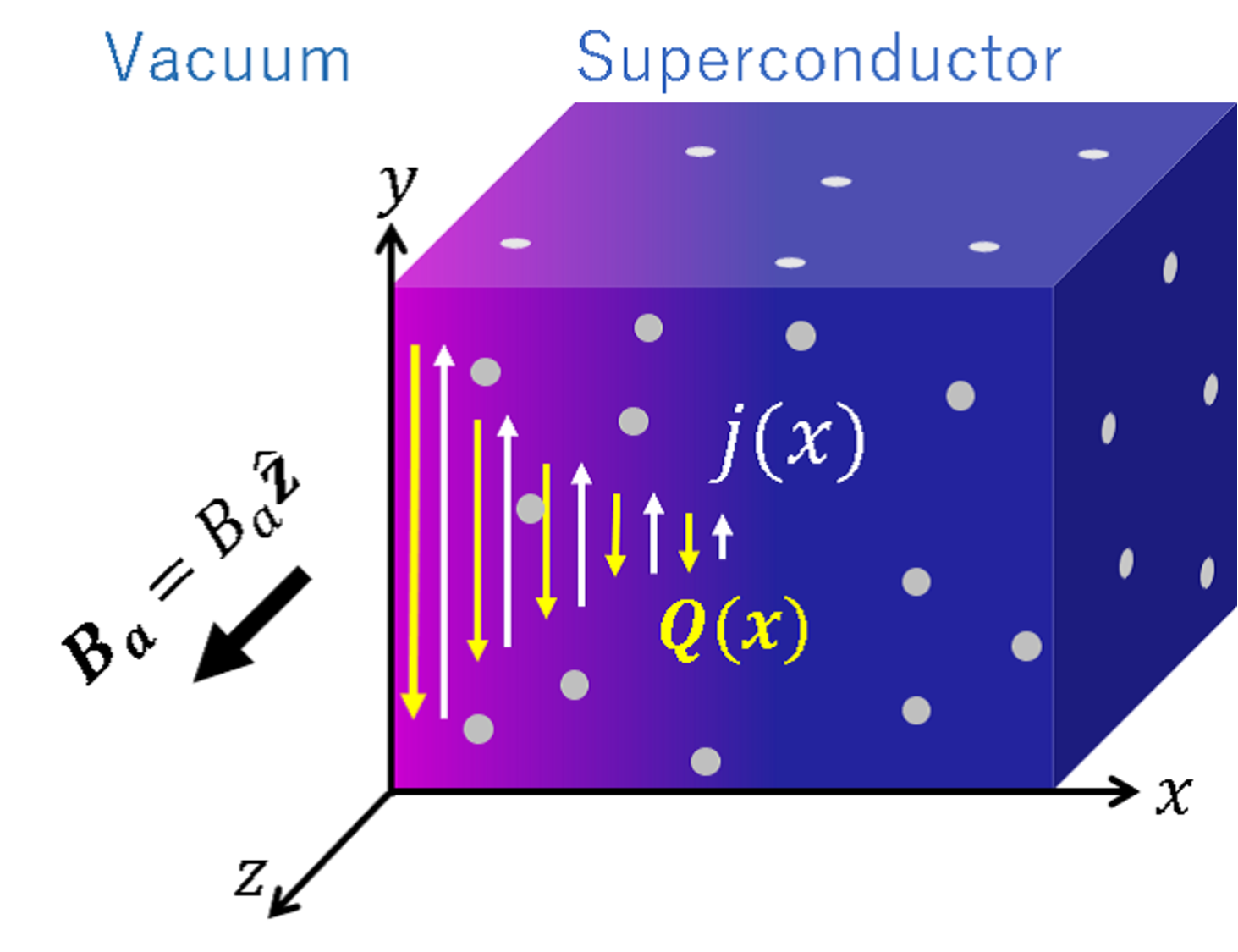}
\caption{
Schematic of a semi-infinite superconductor ($x>0$)
with uniformly distributed nonmagnetic impurities
(gray dots) in an applied magnetic field
$\mathbf{B}_a=B_a\hat{\mathbf{z}}$ parallel to the surface.
The white and yellow arrows indicate the screening
current density $\mathbf{j}(x)$ and the gauge-invariant
superfluid momentum $\mathbf{Q}(x)$, respectively.
}
\label{fig1}
\end{figure}

The present work addresses this question using nonlinear, nonlocal Eilenberger theory, in which nonlocal screening and current-induced pair breaking are treated self-consistently.
To isolate the effect of nonmagnetic impurity scattering, the mean free path $\ell$ is assumed to be spatially uniform and is varied at fixed $\kappa_0$.
Consider an isotropic $s$-wave superconductor occupying the half-space $x>0$ with a flat, specular surface at $x=0$ [Fig.~\ref{fig1}].
An applied dc magnetic field $\mathbf B_a=B_a\hat{\mathbf z}$ induces a screening current along $\hat{\mathbf y}$.

\begin{table*}[t]
\caption{Microscopic theories of the low-temperature superheating field within the weak-coupling approximation, following Ref.~\cite{clean}. The intrinsic ratio $\lambda_0/\xi_0$ is fixed as the mean free path $\ell$ is varied. The dirty-limit result applies to both ranges of $\lambda_0/\xi_0$. Here $B_{c0}=B_c(0)$, where $B_c(T)$ is the thermodynamic critical field.}
\label{regimes}
\begin{ruledtabular}
\renewcommand{\arraystretch}{1.13}
\begin{tabular}{p{\dimexpr.39\linewidth-2\tabcolsep\relax}%
p{\dimexpr.32\linewidth-2\tabcolsep\relax}%
p{\dimexpr.29\linewidth-2\tabcolsep\relax}}
Intrinsic $\lambda_0/\xi_0$ & Mean free path $\ell$ & Theory\\
\hline
\multirow{3}{*}{$\lambda_0/\xi_0\gg1$ (e.g., Nb$_3$Sn, NbN)}
& Clean limit ($\ell\gg\xi_0$) & Refs.~\cite{Galaiko,Cat,Lin}. $\Bsh(0)/B_{c0}=0.84$.\\
& Intermediate ($\ell\sim\xi_0$) & Ref.~\cite{Lin}. $0.84\lesssim\Bsh(0)/B_{c0}\lesssim0.88$.\\
\cline{2-3}
& \multirow{2}{*}[-1.0pt]{Dirty limit ($\ell\ll\xi_0$)} & \multirow{2}{*}[-1.0pt]{Refs.~\cite{Lin,Usadel,Dynes}. $\Bsh(0)/B_{c0}\simeq0.8$.}\\
\cline{1-1}
\multirow{3}{*}{$\lambda_0/\xi_0\lesssim1$ (e.g., Nb)}&&\\
\cline{2-3}
& Intermediate ($\ell\sim\xi_0$) & Present work.\\
& Clean limit ($\ell\gg\xi_0$) & Ref.~\cite{clean}.\\
\end{tabular}
\end{ruledtabular}
\end{table*}

Following Ref.~\cite{clean}, energies and lengths are measured in units of $\Delta_0$ and $\xi_0$, respectively.
The units of magnetic flux density and current density are $B_{c0}=\Delta_0\sqrt{\mu_0N_0}$ and
$J_0:=B_{c0}/(\mu_0\lambda_0)$, where $N_0$ is the single-spin density of states at the Fermi level in the normal state.
The phase $\chi$ of the pair potential is absorbed into the dimensionless gauge-invariant wave vector
$\mathbf Q=\xi_0[\nabla\chi+(2\pi/\phi_0)\mathbf A]$, where $\mathbf A$ is the vector potential and $\phi_0$ is the flux quantum. In this representation $\Delta$ is real.

The Eilenberger equations and normalization condition for the normal and anomalous propagators $g_n$, $f_n$, and $f_n^\dagger$ read~\cite{Eilenberger,Lin, Sauls}
\begin{eqnarray}
&&\Bigl[\widetilde\Omega_n+\frac{\pi}{2}\hat{\mathbf v}
\cdot(\bar\nabla+i\mathbf Q)\Bigr]f_n
=\widetilde\Delta_n g_n,
\label{eq:eilenberger_f}\\
&&\Bigl[\widetilde\Omega_n-\frac{\pi}{2}\hat{\mathbf v}
\cdot(\bar\nabla-i\mathbf Q)\Bigr]f_n^\dagger
=\widetilde\Delta_n^\dagger g_n,
\label{eq:eilenberger_fd}\\
&&g_n^2+f_nf_n^\dagger=1,
\label{eq:eilenberger_norm}
\end{eqnarray}
where $\bar\nabla=\xi_0\nabla$ and $\hat{\mathbf v}$ denotes the direction of the Fermi velocity. 
In the self-consistent Born approximation for isotropic nonmagnetic scattering~\cite{Lin},
\begin{eqnarray}
\widetilde\Omega_n &=& \Omega_n+\gamma\av{g_n},
\label{eq:omega_tilde}\\
\widetilde\Delta_n &=& \Delta+\gamma\av{f_n},
\label{eq:Delta_tilde}\\
\widetilde\Delta_n^\dagger &=& \Delta^*+\gamma\av{f_n^\dagger},
\label{eq:Delta_tilde_d}
\end{eqnarray}
where $\av{\cdots}$ denotes a Fermi-surface average, $\Omega_n=(2n+1)\pi t$, and $t:=k_BT/\Delta_0$.
The elastic scattering time $\tau=\ell/v_F$ sets the dimensionless scattering rate $\gamma= \hbar /(2\tau \Delta_0)=(\pi/2)(\xi_0 /\ell)$. 
In the uniform zero-current state, the propagators are isotropic. Since $\av{g_n}f_n-\av{f_n}g_n=0$ and likewise for $f_n^\dagger$, the impurity terms cancel in Eqs.~(\ref{eq:eilenberger_f}) and (\ref{eq:eilenberger_fd}). 
Consistent with Anderson's theorem~\cite{Anderson,Lin}, the bulk gap, $T_c$, and $B_c(T)$ are independent of $\ell$ for fixed pairing interaction and $N_0$.
Superflow makes the propagators anisotropic, so scattering can modify both the screening current and the suppression of the gap even at fixed $B_c(T)$.

The gap equation, the current density, and Maxwell's equations have the same form as in the clean limit,
\begin{eqnarray}
&&\Delta\ln\frac{T}{T_c}
+2\pi t\sum_{n\geq0}\Bigl(\frac{\Delta}{\Omega_n}
-\av{f_n}\Bigr)=0,
\label{eq:gap}\\
&&\mathbf j=-2\pi\sqrt{6}\,t\sum_{n\geq0}
\av{\hat{\mathbf v}\,{\rm Im}\,g_n},
\label{eq:current}\\
&&\bar\nabla\times\mathbf Q
=\frac{\sqrt{6}}{\pi\kappa_0}\mathbf b,
\label{eq:maxwell_Q_b}\\
&&\bar\nabla\times\mathbf b=\frac{1}{\kappa_0}\mathbf j.
\label{eq:maxwell_b_j}
\end{eqnarray}
Here $\mathbf b=\mathbf B/B_{c0}$ and $\mathbf j$ is the current density in units of $J_0$.

For the Meissner state, $\Delta=\Delta(\bar x)$, $\mathbf Q=Q(\bar x)\hat{\mathbf y}$, and $\mathbf b=b(\bar x)\hat{\mathbf z}$, with $\bar x=x/\xi_0$.
The propagators obey specular reflection at $\bar x=0$.
Deep in the bulk, $Q\to0$ and $\Delta\to\Delta_b(T)$, the zero-field bulk gap.
Following Ref.~\cite{clean} and its Supplemental Material, the Meissner branch is traced by prescribing $Q_s=Q(0)$ and solving Eqs.~(\ref{eq:eilenberger_f})--(\ref{eq:maxwell_b_j}) self-consistently in the Riccati parametrization~\cite{Schopohl}.
Equation~(\ref{eq:maxwell_Q_b}) then gives the applied field $b_a(Q_s)=B_a/B_{c0}=(\pi\kappa_0/\sqrt{6})Q'(0)$, where a prime denotes differentiation with respect to $\bar x$.
The stability of the Meissner state is then examined against small perturbations (see Refs.~\cite{GL,Cat,Pathirana2023,KuboJbd} for related stability analyses).

Stability is tested at fixed $B_a$, allowing $Q_s$ to vary.
At the metastability limit, the second variation of the Gibbs free energy first loses positive definiteness. 
The corresponding zero mode is found by linearizing the self-consistency equations about the Meissner state~\cite{clean}.
For a wave number $k$ along the screening current, the perturbations take the form
\begin{eqnarray}
\delta\Delta &=& \eta(\bar x)\cos(\bar k\bar y),
\label{eq:dDelta}\\
\delta\mathbf Q &=& W(\bar x)\sin(\bar k\bar y)\,\hat{\mathbf x}
+V(\bar x)\cos(\bar k\bar y)\,\hat{\mathbf y},
\label{eq:dQ}
\end{eqnarray}
where $\bar k=k\xi_0$ and $\bar y=y/\xi_0$.
The perturbations decay in the bulk. At the surface, $\delta b_z(0,\bar y)=0$ requires $V'(0)-\bar k W(0)=0$.
Impurity scattering couples the perturbed propagators through their Fermi-surface averages,
\begin{eqnarray}
\delta\widetilde\Omega_n &=& \gamma\av{\delta g_n},
\label{eq:delta_omega_tilde}\\
\delta\widetilde\Delta_n &=& \delta\Delta+\gamma\av{\delta f_n},
\label{eq:delta_Delta_tilde}\\
\delta\widetilde\Delta_n^\dagger &=&
\delta\Delta^*+\gamma\av{\delta f_n^\dagger}.
\label{eq:delta_Delta_tilde_d}
\end{eqnarray}
For each Matsubara index $n$ and perturbation wave number $k$, these variations are determined self-consistently with the linearized Riccati equations.

As demonstrated in Ref.~\cite{clean}, the instability against one-dimensional perturbations ($\bar k=0$) occurs at the first maximum of the surface magnetic field $B_a(Q_s)$.
The same argument holds in the presence of impurity scattering.
The one-dimensional stability limit is thus determined first, followed by an examination of whether
two-dimensional perturbations ($\bar k>0$) become unstable at a lower field.
Let $B_{\rm inst}(\bar k)$ denote the lowest applied field at which the linearized equations admit a nonzero
solution satisfying the fixed-field boundary conditions for a given $\bar k$.
The superheating field is then given by $\Bsh=\min_{\bar k\geq0}B_{\rm inst}(\bar k)$.
For the finite-$\ell$ cases compared at different numerical resolutions, $B_{\rm inst}(0)$ changed by less than $0.2\%$.

\begin{figure}[t]
\centering
\includegraphics[width=\columnwidth]{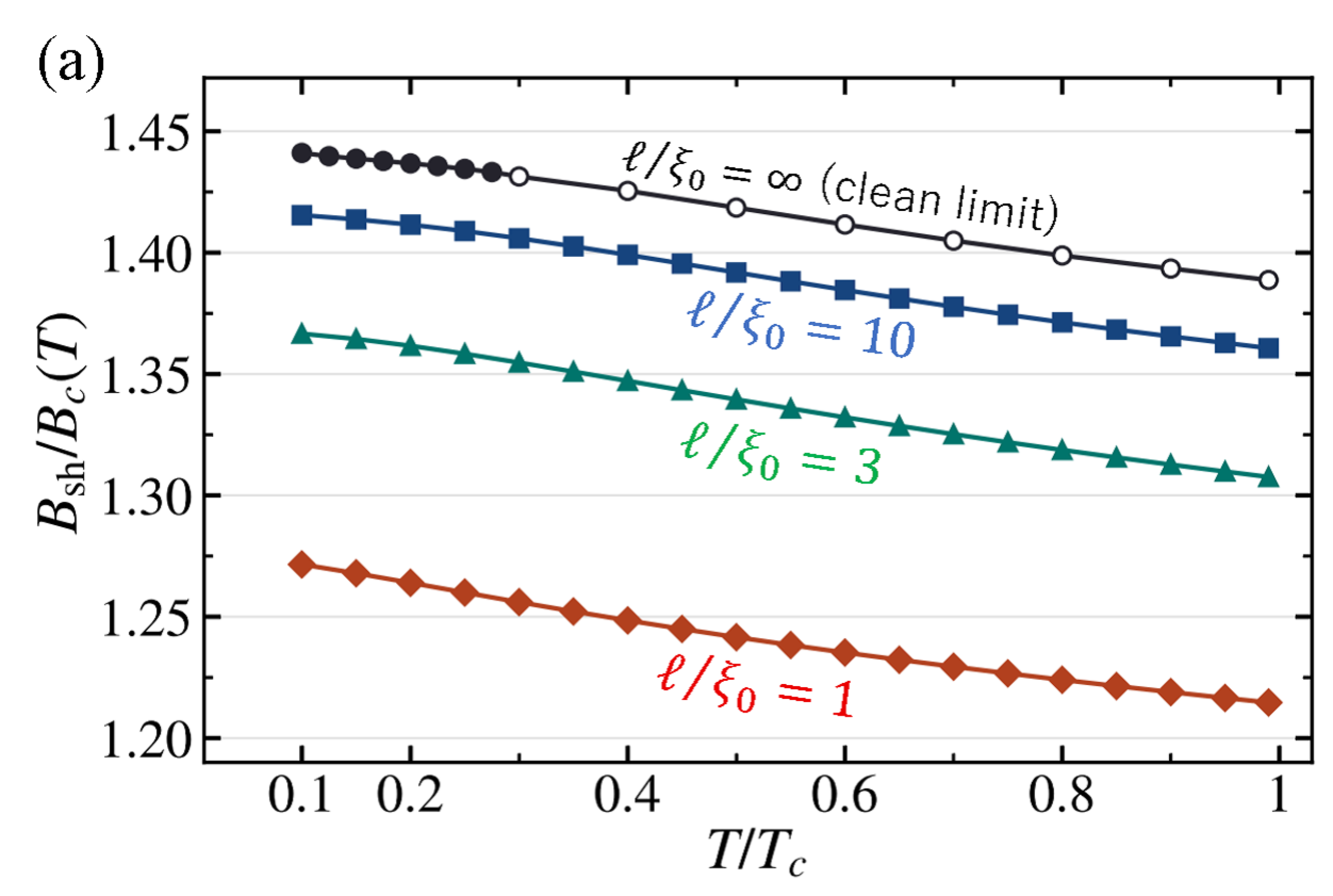}
\includegraphics[width=\columnwidth]{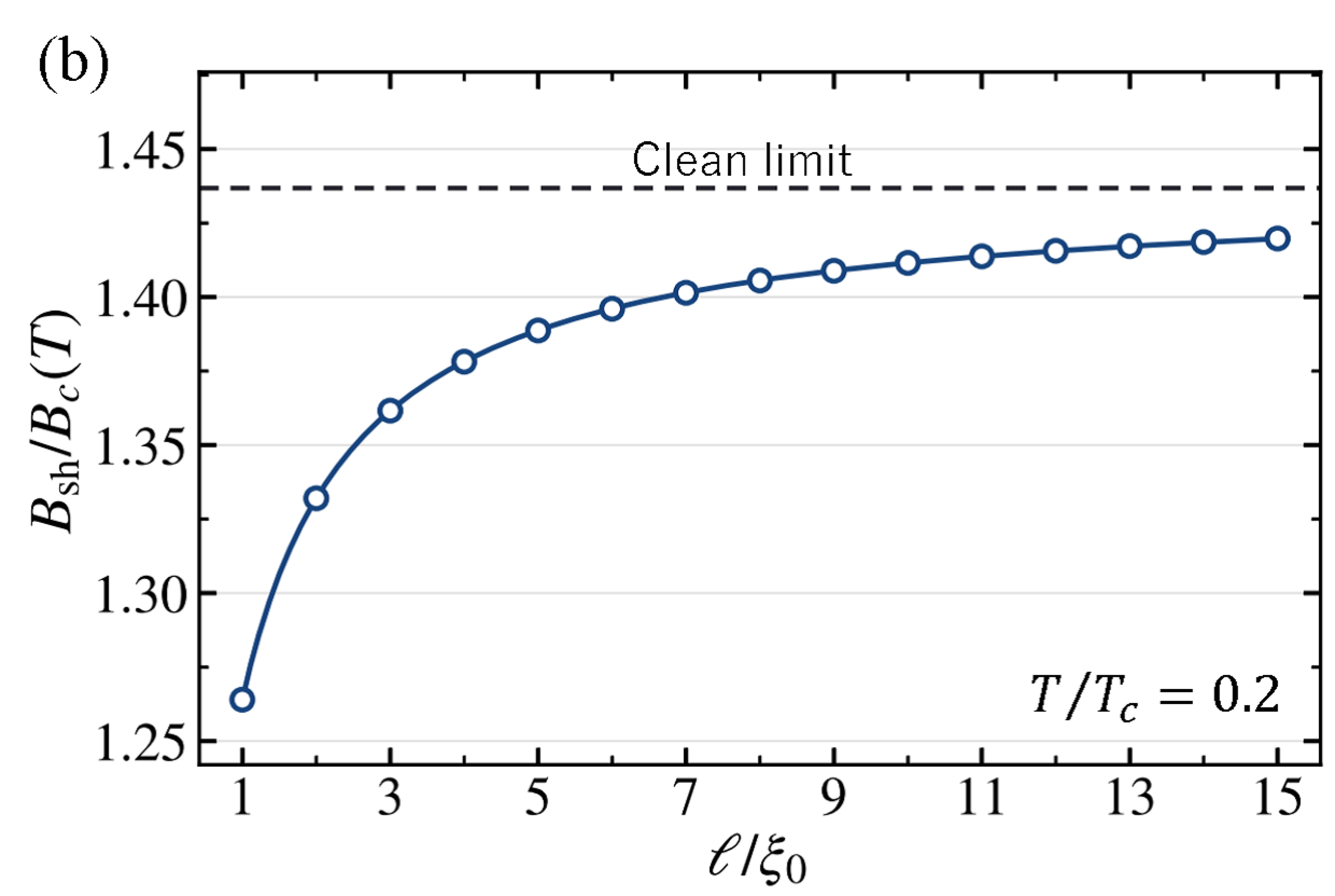}
\caption{Superheating field for $\kappa_0=0.732$.
(a) Temperature dependence at fixed $\ell$.
(b) Mean free path dependence at $T/T_c=0.2$.
The solid curve in (b) represents the fit given by Eq.~(\ref{fit}), and the dashed line indicates the
clean limit.}
\label{fig2}
\end{figure}

The intrinsic parameter is set to $\kappa_0=0.732$, corresponding to $\kappa_{\rm GL}\simeq0.7$ in the
clean limit, consistent with experimental evidence that high-purity Nb lies close to the type-I--type-II boundary~\cite{clean,Backs,Ooi2021,Ooi2025,McFadden}.

As shown in Fig.~\ref{fig2}(a), a shorter mean free path gives a lower $\Bsh/B_c$ over the entire
temperature range $0.1\le T/T_c\le0.99$. 
For $\ell/\xi_0=3$ and 10, $\Bsh$ is determined by the one-dimensional instability at all temperatures
studied. 
For $\ell/\xi_0=1$, the one-dimensional instability occurs first at $T/T_c\leq0.45$, while at $T/T_c\geq0.5$ the one- and two-dimensional instability fields cannot be distinguished within the numerical accuracy of $0.5\%$.
These results are consistent with GL theory near $T_c$.
The GL parameters are $\kappa_{\rm GL}=0.76$, 0.90, and 1.29 for $\ell/\xi_0=10$, 3, and 1, respectively.
The first two values are below the critical value $\kappa_{\rm GL}\simeq1.15$ separating the
one- and two-dimensional instability regimes in GL theory~\cite{GL}, whereas the last value is above it.
However, even for $\ell=\xi_0$, the difference between the one- and two-dimensional instability
fields in the GL limit is only $B_{\rm inst}(0)-\Bsh\simeq2.7\times10^{-5}B_c$,
well below the numerical accuracy of the present Eilenberger calculations.

Figure~\ref{fig2}(b) shows $\Bsh/B_c(T)$ at $T/T_c=0.2$ as a function of the mean free path.
As $\ell/\xi_0$ decreases from 15 to 1, $\Bsh/B_c$ decreases monotonically.
For $\kappa_0\gg 1$, the microscopic calculation~\cite{Lin} at $T/T_c=0.2$ showed a nonmonotonic dependence of $\Bsh$ on the mean free path, with a maximum at $\ell/\xi_0 \simeq 6$.
A recent Eliashberg calculation in the large-$\kappa$ limit also found a maximum of $\Bsh$ at a finite impurity scattering rate for Nb$_3$Sn at $T=0$~\cite{Paudel}.
In contrast, the present calculation for $\kappa_0=0.732$ shows a monotonic suppression of $\Bsh$ with increasing impurity scattering, with no maximum at an intermediate mean free path in the range studied.
A least-squares fit to the 15 points in Fig.~\ref{fig2}(b), constrained to recover the clean limit, gives
\begin{eqnarray}
\frac{\Bsh}{B_c}\biggr|_{T/T_c=0.2}
\simeq
\left(
1-\frac{0.185}{\ell/\xi_0+0.54}
\right)
\frac{B_{\rm sh}^{\rm clean}}{B_c}\biggr|_{T/T_c=0.2}.
\label{fit}
\end{eqnarray}
Here, $B_{\rm sh}^{\rm clean}/B_c(T)\simeq1.437$ at $T/T_c=0.2$.
Equation~(\ref{fit}) reproduces the calculated values within $0.05\%$ over $1\leq\ell/\xi_0\leq15$.

The case $\ell/\xi_0\simeq1$ is of particular practical interest because this mean free path is close to the
optimal range for reducing the RF surface resistance of nitrogen-doped Nb cavities~\cite{Gonnella2016,Martinello2016}.
In this regime, $\Bsh$ is reduced by more than $10\%$ compared with the clean-limit value.

In summary, the nonlinear nonlocal Eilenberger stability problem has been solved for a Nb-like superconductor with uniform nonmagnetic impurity scattering, extending the clean-limit calculation of Ref.~\cite{clean} to the intermediate-scattering regime.
At $T/T_c=0.2$, $\Bsh$ decreases monotonically with increasing impurity scattering over $1\leq\ell/\xi_0\leq15$, in contrast to the nonmonotonic behavior found in the large-$\kappa_0$ limit~\cite{Lin}.
For $\ell=\xi_0$, a mean free path relevant to high-$Q_0$ Nb cavities, $\Bsh$ is about $12\%$ below the clean-limit value. 
Using $B_c(0.2T_c)\simeq200\,\mathrm{mT}$ and the TESLA conversion factor $4.26\,\mathrm{mT}/(\mathrm{MV/m})$~\cite{clean,Aune}, this gives $\Bsh\simeq253\,\mathrm{mT}$ and an intrinsic
accelerating-gradient limit of about $59\,\mathrm{MV/m}$.

In practice, Nb cavities generally quench at fields well below their intrinsic limits.
Surface imperfections and material defects are believed to play an important role in limiting the attainable fields~\cite{Kubo_2015,Lechner,LechnerCorrugation,Iwashita,Kubo_pit,Xie,Pack2020,Ferrand2023,Antoine2019}.
The present results thus provide a microscopic reference for distinguishing the intrinsic field limit of high-$Q_0$ Nb cavities from extrinsic limitations.

In actual cavities, impurity concentrations can also vary with depth, and the resulting nonuniform scattering can redistribute the screening current~\cite{Usadel,Sauls,Kubo2017}.
Extending the present nonlocal stability calculation to such impurity profiles is an important next step.
Another extension is to include strong-coupling effects, which have recently been studied in the large-$\kappa$ limit within Eliashberg theory~\cite{Paudel}.

\begin{acknowledgments}
This work was supported by the U.S.-Japan Science and Technology Cooperation Program in High Energy Physics under Grant No. 2026-15-1, and by JSPS KAKENHI under Grant Nos. JP26K03209 and JP26K00665.
\end{acknowledgments}


\begin{thebibliography}{47}
\bibitem{Fink} H. J. Fink and A. G. Presson, Stability limit of the superheated Meissner state due to three-dimensional fluctuations of the order parameter and vector potential, Phys. Rev. \textbf{182}, 498 (1969).

\bibitem{Padamsee} H. Padamsee, 50 years of success for SRF accelerators: A review, Supercond. Sci. Technol. \textbf{30}, 053003 (2017).

\bibitem{GurevichRF} A. Gurevich, Theory of RF superconductivity for resonant cavities, Supercond. Sci. Technol. \textbf{30}, 034004 (2017).

\bibitem{KuboRRR} T. Kubo, How high a field has been and can be achieved in superconducting bulk niobium cavities: The role of RRR, Jpn. J. Appl. Phys. \textbf{64}, 018002 (2025).

\bibitem{clean} T. Kubo, Superheating field of clean superconductors near the type-I--type-II boundary: The low-temperature Meissner stability limit of niobium, Phys. Rev. Accel. Beams \textbf{29}, L111201 (2026).

\bibitem{Galaiko} V. P. Galaiko, Stability limits of the superconducting state in a magnetic field for superconductors of the second kind, Sov. Phys. JETP \textbf{23}, 475 (1966).

\bibitem{Cat} G. Catelani and J. P. Sethna, Temperature dependence of the superheating field for superconductors in the high-$\kappa$ London limit, Phys. Rev. B \textbf{78}, 224509 (2008).

\bibitem{Lin} F. Pei-Jen Lin and A. Gurevich, Effect of impurities on the superheating field of type-II superconductors, Phys. Rev. B \textbf{85}, 054513 (2012).

\bibitem{Usadel} T. Kubo, Superheating fields of semi-infinite superconductors and layered superconductors in the diffusive limit: Structural optimization based on the microscopic theory, Supercond. Sci. Technol. \textbf{34}, 045006 (2021).

\bibitem{Dynes} T. Kubo, Superfluid flow in disordered superconductors with Dynes pair-breaking scattering: Depairing current, kinetic inductance, and superheating field, Phys. Rev. Res. \textbf{2}, 033203 (2020);  \textbf{6}, 039002(E) (2024).

\bibitem{N}
A. Grassellino, A. Romanenko, D. Sergatskov,
O. Melnychuk, Y. Trenikhina, A. Crawford,
A. Rowe, M. Wong, T. Khabiboulline, and F. Barkov,
Nitrogen and argon doping of niobium for superconducting
radio frequency cavities: A pathway to highly efficient
accelerating structures,
Supercond. Sci. Technol. \textbf{26}, 102001 (2013).

\bibitem{Konomi}
T. Konomi \textit{et al.},
Trial of nitrogen infusion and nitrogen doping by using J-PARC furnace,
in \textit{Proceedings of the 18th International Conference on RF Superconductivity (SRF2017), Lanzhou, China} (JACoW, Geneva, Switzerland, 2018), pp. 775--778.

\bibitem{Chen2018} S. Chen \textit{et al.}, Successful nitrogen doping of 1.3 GHz single cell superconducting radio-frequency cavities, Chin. Phys. Lett. \textbf{35}, 037401 (2018).

\bibitem{Dhakal_review}
P. Dhakal, Nitrogen doping and infusion in SRF cavities: A review,
Physics Open \textbf{5}, 100034 (2020).

\bibitem{Ti} P. Dhakal, G. Ciovati, P. Kneisel, and G. R. Myneni, Enhancement in quality factor of SRF niobium cavities by material diffusion, IEEE Trans. Appl. Supercond. \textbf{25}, 3500104 (2015).

\bibitem{Lechner2021} E. M. Lechner, J. W. Angle, F. A. Stevie, M. J. Kelley, C. E. Reece, and A. D. Palczewski, RF surface resistance tuning of superconducting niobium via thermal diffusion of native oxide, Appl. Phys. Lett. \textbf{119}, 082601 (2021).

\bibitem{O} H. Hu, Y.-K. Kim, and D. Bafia, Impact of nitrogen and oxygen interstitials on niobium SRF cavity performance, Appl. Phys. Lett. \textbf{128}, 112601 (2026).

\bibitem{Posen2020} S. Posen, A. Romanenko, A. Grassellino, O. S. Melnychuk, and D. A. Sergatskov, Ultralow surface resistance via vacuum heat treatment of superconducting radio-frequency cavities, Phys. Rev. Applied \textbf{13}, 014024 (2020).

\bibitem{Ito2021} H. Ito, H. Araki, K. Takahashi, and K. Umemori, Influence of furnace baking on Q--E behavior of superconducting accelerating cavities, Prog. Theor. Exp. Phys. \textbf{2021}, 071G01 (2021).

\bibitem{Pan2024} W. Pan \textit{et al.}, High Q and high gradient performance of the first medium-temperature baking 1.3 GHz cryomodule, Phys. Rev. Accel. Beams \textbf{27}, 092003 (2024).

\bibitem{Bate2025} C. Bate, K. Kasprzak, D. Reschke, L. Steder, L. Trelle, H. Weise, M. Wiencek, and J. Wolff, Correlation of srf performance to oxygen diffusion length of medium temperature heat treated cavities, Supercond. Sci. Technol. \textbf{38}, 025003 (2025).

\bibitem{Yu2025} M. Yu \textit{et al.}, The trade-off behavior between the quality factor and the maximum accelerating gradient for the medium-temperature baked niobium cavities, Vacuum \textbf{242}, 114760 (2025).

\bibitem{Eilenberger} G. Eilenberger, Transformation of Gorkov's equation for type II superconductors into transport-like equations, Z. Phys. \textbf{214}, 195 (1968).

\bibitem{Sauls} V. Ngampruetikorn and J. A. Sauls, Effect of inhomogeneous surface disorder on the superheating field of superconducting RF cavities, Phys. Rev. Res. \textbf{1}, 012015(R) (2019).

\bibitem{Anderson} P. W. Anderson, Theory of dirty superconductors, J. Phys. Chem. Solids \textbf{11}, 26 (1959).

\bibitem{Schopohl} N. Schopohl, Transformation of the Eilenberger equations of superconductivity to a scalar Riccati equation, arXiv:cond-mat/9804064 (1998).

\bibitem{GL} M. K. Transtrum, G. Catelani, and J. P. Sethna, Superheating field of superconductors within Ginzburg--Landau theory, Phys. Rev. B \textbf{83}, 094505 (2011).

\bibitem{Pathirana2023}
W. P. M. R. Pathirana and A. Gurevich,
Superheating field in superconductors with nanostructured surfaces,
Front. Electron. Mater. \textbf{3}, 1246016 (2023).

\bibitem{KuboJbd}
T. Kubo,
Microscopic equivalence of the barrier-disappearance and
depairing criteria in a superconducting thin-film strip,
Phys. Rev. B (accepted),
\href{https://doi.org/10.1103/pwqf-cj64}{doi:10.1103/pwqf-cj64} (2026).

\bibitem{Backs} A. Backs, M. Schulz, V. Pipich, M. Kleinhans, P. B\"oni, and S. M\"uhlbauer, Universal behavior of the intermediate mixed state domain formation in superconducting niobium, Phys. Rev. B \textbf{100}, 064503 (2019).

\bibitem{Ooi2021} S. Ooi, M. Tachiki, T. Konomi, T. Kubo, A. Kikuchi, S. Arisawa, H. Ito, and K. Umemori, Observation of intermediate mixed state in high-purity cavity-grade Nb by magneto-optical imaging, Phys. Rev. B \textbf{104}, 064504 (2021).

\bibitem{Ooi2025} S. Ooi, M. Tachiki, T. Mochiku, H. Ito, T. Kubo, A. Kikuchi, S. Arisawa, and K. Umemori, Dynamical visualization of attractively interacting single vortices in type-II/1 superconducting Nb by magneto-optical imaging, Phys. Rev. B \textbf{111}, 094519 (2025).

\bibitem{McFadden} R. M. L. McFadden, J. W. Angle, E. M. Lechner, M. J. Kelley, C. E. Reece, M. A. Coble, T. Prokscha, Z. Salman, A. Suter, and T. Junginger, Niobium's intrinsic coherence length and penetration depth revisited using low-energy muon spin spectroscopy and secondary-ion mass spectrometry, Phys. Rev. B \textbf{113}, L060508 (2026).

\bibitem{Paudel} R. Paudel and A. Gurevich, Superheating field of extreme type-II superconductors calculated from the Eliashberg theory, arXiv:2608.29842 (2026).

\bibitem{Gonnella2016} D. Gonnella, F. Furuta, M. Ge, J. Kaufman, P. N. Koufalis, M. Liepe, and J. T. Maniscalco, Dependence of surface resistance on N-doping level, in Proceedings of IPAC2016, Busan, Korea (JACoW, 2016), pp. 2331--2334. 

\bibitem{Martinello2016} M. Martinello, A. Grassellino, M. Checchin, A. Romanenko, O. Melnychuk, D. A. Sergatskov, S. Posen, and J. F. Zasadzinski, Effect of interstitial impurities on the field dependent microwave surface resistance of niobium, Appl. Phys. Lett. \textbf{109}, 062601 (2016).

\bibitem{Aune} B. Aune \textit{et al.}, Superconducting TESLA cavities, Phys. Rev. ST Accel. Beams \textbf{3}, 092001 (2000).

\bibitem{Kubo_2015}
T. Kubo,
Field limit and nano-scale surface topography of superconducting
radio-frequency cavity made of extreme type II superconductor,
Prog. Theor. Exp. Phys. \textbf{2015}, 063G01 (2015).

\bibitem{Lechner}
O. Hryhorenko, A.-M. Valente-Feliciano, and E. M. Lechner,
Electropolishing-induced topographic defects in niobium:
Insights and implications for superconducting radio frequency
applications,
Supercond. Sci. Technol. \textbf{39}, 025014 (2026).

\bibitem{LechnerCorrugation}
E. M. Lechner, B. F. Redman, T. S. Cahall, and A.-M. Valente-Feliciano,
Failure of conventional roughness metrics in assessing
field-limiting mesoscopic topography in superconducting
radio frequency Nb films on Cu,
J. Appl. Phys. \textbf{140}, 233904 (2026).

\bibitem{Iwashita}
Y. Iwashita, Y. Tajima, and H. Hayano,
Development of high resolution camera for observations
of superconducting cavities,
Phys. Rev. ST Accel. Beams \textbf{11}, 093501 (2008).

\bibitem{Kubo_pit}
T. Kubo,
Magnetic field enhancement at a pit on the surface of
a superconducting accelerating cavity,
Prog. Theor. Exp. Phys. \textbf{2015}, 073G01 (2015).

\bibitem{Xie}
Y. Xie and M. Liepe,
Quench and field dependent surface resistance studies using
a single cell cavity with artificial pits,
in \textit{Proceedings of the 16th International Conference
on RF Superconductivity (SRF2013), Paris, France}
(JACoW, Geneva, Switzerland, 2014), pp. 378--391.

\bibitem{Pack2020}
A. R. Pack, J. Carlson, S. Wadsworth, and M. K. Transtrum,
Vortex nucleation in superconductors within time-dependent
Ginzburg-Landau theory in two and three dimensions:
Role of surface defects and material inhomogeneities,
Phys. Rev. B \textbf{101}, 144504 (2020).

\bibitem{Ferrand2023}
G. Ferrand, C. Z. Antoine, and S. S. Savane,
rf simulation of niobium grains and peak magnetic field enhancement,
Phys. Rev. Accel. Beams \textbf{26}, 103102 (2023).

\bibitem{Antoine2019}
C. Z. Antoine, Influence of crystalline structure on rf dissipation in superconducting niobium, Phys. Rev. Accel. Beams \textbf{22}, 034801 (2019).

\bibitem{Kubo2017}
T. Kubo,
Multilayer coating for higher accelerating fields in superconducting radio-frequency cavities: A review of
theoretical aspects, Supercond. Sci. Technol. \textbf{30}, 023001 (2017).
\end{thebibliography}
\end{document}